\documentclass{spie2025}

\usepackage{spie2025_extra}
\usepackage{amsmath}

\title{Computationally Efficient Metal-Oxide Interface Modeling for Multiphysics Phase Field Analysis of Memristive Thin Films}

\author{John F. Sevic\thanks{Corresponding author: john.sevic@erau.edu}}\affil{Department of Electrical, Computer, and Software Engineering}
\affil{Embry-Riddle Aeronautical University}
\affil{3400 Willow Lake Road, Prescott, AZ, USA 86303}

\date{}

\begin{document}

\maketitle
\thispagestyle{empty}

\begin{abstract}
Our multiphysics phase field method has been previously applied to the computational study of transition metal oxide thin-film memristive \textit{current-voltage} behavior and conducting filament morphology. In these thin films, charge transport arises from both bulk ionic redistribution and interface phenomena associated with the metallic contacts. The interface significantly influences the terminal \textit{current-voltage} characteristics through energy-barrier modulation controlled by interface-state occupancy and the resulting electrostatic screening, together with the stochastic local density of states (LDOS). In this work, we extended our previously reported multiphysics phase field method, which successfully reproduced conducting filament morphology and bulk transport behavior, by introducing a variational interface-state occupancy model for metal-oxide interfaces. Our method captures interface energy-barrier modulation within a unified variational framework without requiring explicit atomistic or LDOS-level calculations based on first-principles methods. In this way, continuum scalability is preserved while extending the computationally efficient variational character of our existing method.
\end{abstract}

\section{Introduction}

Various computational methods have been proposed for the study of memristive thin films, including continuum transport, phase field, molecular dynamics, and first-principles methods. Phase field methods are particularly appealing due to their computational efficiency and integration with multiphysics. Positioned at the mesoscale, between continuum and first-principles methods, these methods have reproduced self-consistent conducting filament morphology and \textit{current–voltage} hysteresis in various thin films. These methods, including our previous work, have focused primarily on bulk transport phenomena, such as oxygen vacancy redistribution \cite{Sevic2023}\cite{Sevic2025}. While these methods correctly reproduce experimentally observed conducting filament morphology and resistive switching behavior, the influence of interface transport phenomena between the active thin film and metallic contacts has received comparatively less attention \cite{Juston2025}.

For these thin films, interface phenomena play a significant role in memristive behavior and the resulting \textit{current-voltage} response through electrostatic interaction between mobile oxygen vacancies and the metallic contact. In particular, redistribution of oxygen vacancies near the contact modifies the local density of states (LDOS) and associated electrostatic screening, thereby modulating the effective interface barrier height. Consistent with our previous phase field method, this suggests that metal-oxide interface transport could itself be treated using a variational formulation, yielding a mean-field order parameter governing carrier injection across the interface. 

Rather than directly computing the interface LDOS using first-principles methods, we instead represent the collective influence of interface-state occupancy through a mean-field variable coupled self-consistently to the interface vacancy-state density. This permits computationally efficient treatment of interface transport while retaining the essential electrostatic behavior associated with oxygen vacancy redistribution near the metallic contact. By incorporating interface phenomena into our existing phase field method, the present simplified formulation is intended to capture the forward-bias exponential \textit{current-voltage} behavior associated with valence-change thin films, while full hysteretic sweep behavior is deferred to later coupling with the history-dependent bulk model.


\section{Variational Formulation}

In our previous formulation, bulk current was computed from the vacancy-state density and electric field evaluated at the top edge of the thin film under the assumption of an ideal electrical boundary condition. This approach isolates bulk transport and correctly reproduces conducting filament morphology, but it does not explicitly represent carrier injection across a metal-oxide interface. In the present work, we relax this assumption by introducing an interface-state occupancy order parameter that couples to the boundary vacancy-state density and phenomenologically represents interface injection effects.
  
\begin{figure}
\centering
\includegraphics[scale=0.2, angle=0]{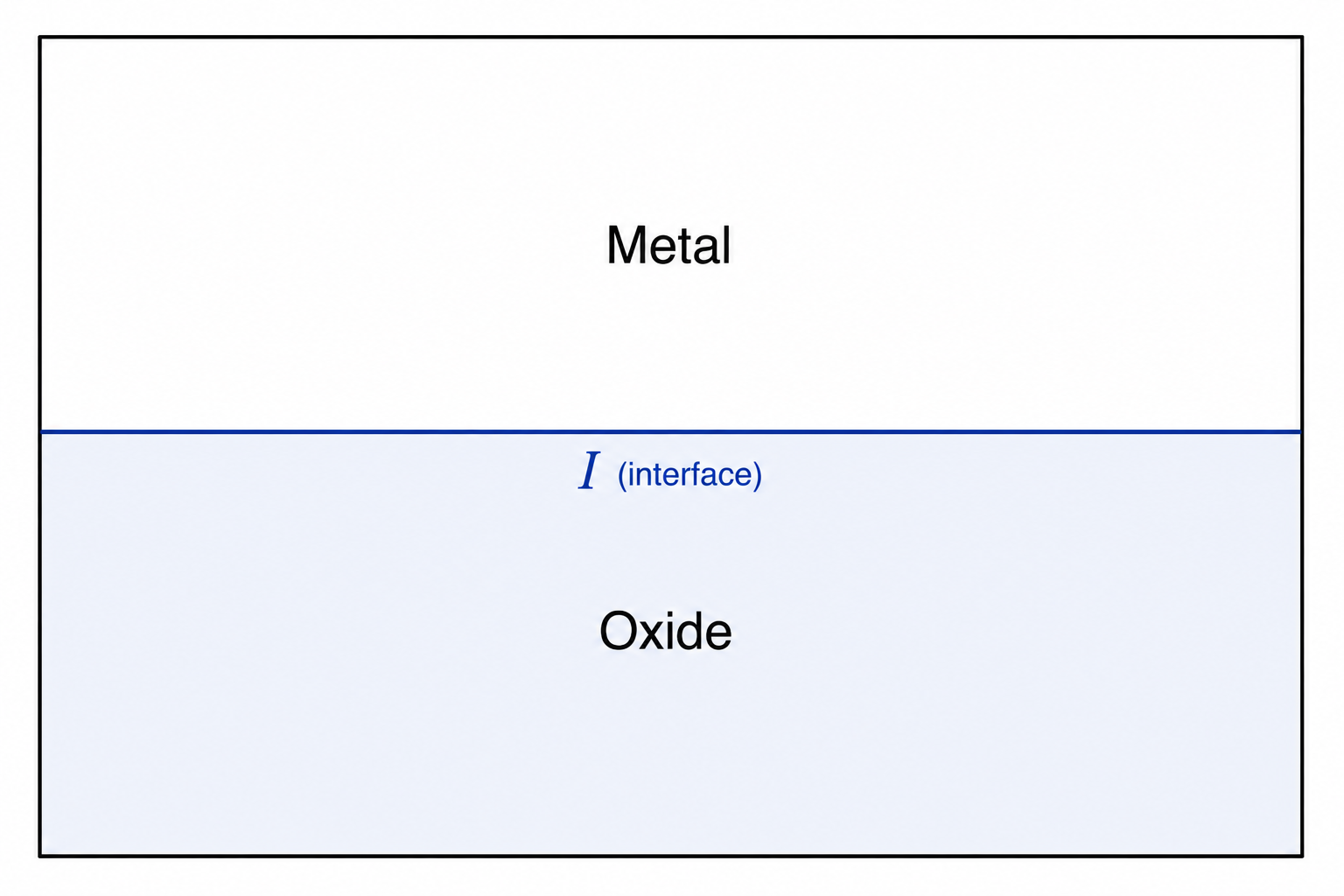}
\caption{Schematic representation of the metal-oxide interface and the interface-state occupancy order parameter, $\phi_i$. Low interface-state occupancy corresponds to Schottky-like transport characterized by a larger energy barrier, while high occupancy corresponds to increasingly ohmic-like transport associated with enhanced electrostatic screening and carrier injection.}
\label{interface}
\end{figure}

Consider now carrier injection across the metal-oxide interface \textit{I} as illustrated by Figure \ref{interface}. Carrier injection is modeled phenomenologically by a normalized mean-field order parameter, $\phi_i$, representing the collective occupancy of stochastic interface states near the metallic contact and their influence on electrostatic screening \cite{Landau1980}. This parameter is constrained so that $0 \leq \phi_i \leq 1$, where $\phi_i \approx 0$ corresponds to Schottky-like interface behavior with an exponential \textit{i-v} response and $\phi_i \approx 1$ corresponds to ohmic-like interface behavior with a symmetric and linear \textit{i-v} response.

We construct a grand-potential functional by asking which interface-state occupancy configuration minimizes the total electrostatic and configurational free energy under bias voltage, yielding

\begin{equation}
\label{interface_grand_potential}
\Omega_i(\phi_i,V)
=
\int_{I}
\biggl[
f_i(\phi_i)
\: + \:
g_{\mathrm{e}}(\phi_i,V)
\:-\:
\phi_i \mu_i(V)
\biggr]\, dS
\end{equation}

where $f_i(\phi_i)$ is a mean-field occupancy free-energy density constructed from our stochastic LDOS framework developed previously, $g_{\mathrm{e}}(\phi_i,V)$ is electrostatic energy density under bias voltage $V$, and $-\phi_i \mu_i(V)$ represents coupling of the interface-state occupancy to the chemical potential imposed by the metallic contact. The order parameter $\phi_i$ is confined to the interface region \textit{I} and does not alter the bulk phase field order parameter governing conducting filament morphology used in our previous work.


To solve for the equilibrium interface state, the stationary point of Equation \ref{interface_grand_potential} is found as

\begin{equation}
\label{interface_stationary_condition_mu}
\frac{\partial f_i(\phi_i)}{\partial \phi_i}
+
\frac{\partial g_{\mathrm{e}}(\phi_i,V)}{\partial \phi_i}
-
\mu_i(V)
= 0
\end{equation}

Because the present approach does not assume physical interface formation through a gradient-energy term, the variational formulation does not yield an evolutionary parabolic PDE, but instead produces a nonlinear equation of state. The solution determines the equilibrium value of the mean-field order parameter, $\phi_i$, through self-consistent balance between interface-state occupancy, electrostatic screening, and chemical-potential coupling at the metal-oxide interface. One advantage of the present approach is that redox effects are incorporated phenomenologically through this coupling term without explicit electrochemical redox modeling.

Let us now consider the physical reasoning behind our choice of analytical expressions for each of the three contributions to Equation \ref{interface_stationary_condition_mu}. The first contribution is the mean-field occupancy free-energy density

\begin{equation}
\label{fi_coupled}
f_i(\phi_i)
=
A_i(G_i)\phi_i(1-\phi_i)
\:+\:
kT N_i(G_i)
\biggl[
\phi_i\ln\phi_i
+
(1-\phi_i)\ln(1-\phi_i)
\biggr]
\end{equation}

Here the interaction term \(A_i(G_i)\phi_i(1-\phi_i)\) is introduced as the lowest-order mean-field contribution that penalizes intermediate interface-state occupancy while leaving the limiting states \(\phi_i \approx 0\) and \(\phi_i \approx 1\) unpenalized. This form is physically consistent with the observed tendency of metal-oxide contacts to behave more like distinct transport regimes than uniformly mixed states, namely a Schottky-like regime with exponential response and an ohmic-like regime with nearly linear response. In this sense, the term does not attempt a first-principles atomistic derivation of interface-state interactions, but instead provides the simplest coarse-grained energetic expression capable of favoring two more definite interface conditions over a permanently intermediate one. The LDOS dependence enters through \(A_i(G_i)\), allowing the strength of this tendency to vary with the local electronic structure at the interface. It is through LDOS function $G_i$ that the present interface formulation is later coupled to the results of our bulk phase field model \cite{Sevic2025}.

The thermal term \(kT\,N_i(G_i)\left[\phi_i\ln\phi_i+(1-\phi_i)\ln(1-\phi_i)\right]\) represents the configurational entropy of mixing associated with partial interface-state occupancy \cite{Bragg1934}\cite{Chen2002}. Unlike the interaction term, which favors more definite low-occupancy or high-occupancy interface conditions, the thermal term favors mixed occupancy by lowering the free energy when the available interface states are more broadly distributed between occupied and unoccupied populations. In this sense, the thermal contribution acts as a homogenizing influence, opposing complete separation into the two limiting transport regimes. The LDOS dependence enters through \(N_i(G_i)\), so that the magnitude of the entropic contribution scales with the effective number of accessible interface states. Together, the interaction and thermal terms provide complementary tendencies: the first promotes more distinct interface states associated with Schottky-like or ohmic-like behavior, while the second resists complete separation and favors partial occupancy through thermal mixing.

The second contribution is the change in electrostatic energy density at the interface and takes the form

\begin{equation}
\label{g_coupled}
g_{\mathrm{e}}(\phi_i,V) = -\frac{g_o}{2}\epsilon_i V^2 \phi_i^2
\end{equation}

A quadratic dependence on $\phi_i$ is used because the electrostatic energy associated with interfacial charge accumulation and screening is expected to scale with the square of the effective occupancy, whereas a linear dependence provides only a first-order bias and does not adequately represent electrostatic self-interaction associated with space-charge buildup. The constant $g_o$ is chosen so that the units of $g_{\mathrm{e}}(\phi_i,V)$ are $eV/nm^2$, and $\epsilon_i$ is the dielectric constant of the oxide at the interface. The negative sign indicates that bias voltage lowers the grand potential defined by Equation \ref{interface_grand_potential} for occupied interface states that enhance electrostatic screening.

The chemical potential factor appearing in the third term of Equation \ref{interface_grand_potential} is written phenomenologically as

\begin{equation}
\label{mu_coupled}
\mu_i(V)
=
\mu_0
+
\alpha V
+
\gamma \ln\left[\frac{n_y(V)}{n_0}\right]
\end{equation}

where $\mu_0$ is the intrinsic interfacial chemical potential of the oxide, $n_y(V)$ is the top-edge oxygen vacancy density obtained from our previous bulk simulation, and $n_0$ is a normalization constant introduced to render the logarithm dimensionless \cite{Sevic2025}. The second term represents bias-induced electrochemical driving, while the third term accounts for local modulation of interface affinity by the vacancy state at the boundary. Here $\alpha$ and $\gamma$ are phenomenological scaling parameters chosen such that $\mu_i$ is expressed in units of eV.

Phenomenologically, this contribution captures the redox-related thermodynamic bias of the interface, including oxygen-vacancy generation and annihilation at the metallic contact, without introducing explicit reaction kinetics. In the present equilibrium formulation, these effects enter only through the instantaneous local vacancy configuration and electrochemical state. Because this contribution appears in the grand-potential kernel as \(-\phi_i\mu_i(V)\), the sign of \(\mu_i\) determines whether interface-state occupancy is penalized or favored. For \(\mu_i<0\), this term raises the grand potential as \(\phi_i\) increases and therefore disfavors occupancy, consistent with a lower-occupancy, more Schottky-like interface condition. For \(\mu_i>0\), the same term lowers the grand potential as \(\phi_i\) increases and therefore favors occupancy, consistent with a higher-occupancy, more ohmic-like interface condition. In this sense, the present model naturally describes a low-bias regime in which occupancy remains suppressed, followed by a driven regime in which the bias and vacancy-dependent contributions raise \(\mu_i\) sufficiently to promote increased interface-state occupancy.

Insertion of these contributions into Equation \ref{interface_stationary_condition_mu} yields a nonlinear equation in $\phi_i$ parameterized to bias voltage \textit{V}

\begin{equation}
\label{interface_equation_of_state_full}
A_i(G_i)(1-2\phi_i)
+
kT N_i(G_i)
\ln\left[\frac{\phi_i}{1-\phi_i}\right]
-
g_o\epsilon_i V^2\phi_i
-
\left\{
\mu_0
+
\alpha V
+
\gamma \ln\left[\frac{n_y(V)}{n_0}\right]
\right\}
=
0
\end{equation}

whose solution and interpretation we next investigate.

\section{Results}

Table \ref{table_interface_parameters} lists the normalized phenomenological parameters used in our mean-field interface-state occupancy model. Because the present formulation assumes a two-dimensional unit-depth structure, all energetic quantities are defined per unit interface area. At this stage, the parameters should be interpreted as physically motivated normalized quantities rather than values extracted from a specific material system. The primary objective is therefore not parameter fitting, but rather verification that the resulting equilibrium solutions exhibit physically reasonable behavior. In particular, the interaction coefficient $A_i$ and thermal occupancy coefficient $kTN_i$ are chosen to be of comparable magnitude, producing a competition between ordering and configurational mixing. The electrostatic coefficient $g_o\epsilon_i$ is selected to be smaller than the dominant energetic terms, allowing bias voltage to perturb the interface-state occupancy without overwhelming the underlying thermodynamic behavior. Similarly, the chemical-potential parameters $\mu_0$, $\alpha$, and $\gamma$ are chosen such that intrinsic interface energetics, bias voltage, and vacancy-state-density effects all contribute comparably to the stationary solution. As we show subsequently, the resulting interface-state occupancy remains bounded between zero and unity, exhibits smooth monotonic evolution with bias voltage, and responds to variations in thermal energy in a physically expected manner. Collectively, these observations suggest that the parameter set is internally self-consistent and provides a reasonable starting point for future calibration to experimental data.

The relative magnitudes of $A_i$, $kTN_i$, and $g_o\epsilon_i$ are consistent with their intended physical roles within the present mean-field formulation. The interaction coefficient $A_i = 1$ and thermal occupancy coefficient $kTN_i = 1$ are deliberately chosen to be of comparable magnitude, producing a balance between ordering and configurational mixing at the interface. As a result, neither tendency dominates the stationary solution, and the resulting interface-state occupancy remains bounded away from the limiting states over much of the explored bias range. This behavior is physically reasonable because real metal-oxide interfaces are expected to exhibit both thermally driven state mixing and energetic preference for more definite occupancy configurations. In contrast, the electrostatic coefficient $g_o\epsilon_i = 0.1$ is an order of magnitude smaller than the dominant configurational terms. Consequently, the applied electric field perturbs the interface-state occupancy without overwhelming the underlying thermodynamic competition. This hierarchy of magnitudes is reflected in the numerical solutions, where bias produces a smooth evolution of interface-state occupancy while preserving bounded and well-behaved stationary solutions. Collectively, these observations suggest that the chosen parameter values provide a physically plausible balance between ordering, thermal mixing, and electrostatic screening.

The negative value of $\mu_0$ establishes a low-occupancy equilibrium interface state in the absence of bias. This is consistent with the stochastic LDOS picture developed in our bulk phase field model, where defect location and energy depth vary spatially and only the lowest-energy states are expected to be occupied under zero-bias conditions \cite{Sevic2025}. In that picture, transition to higher-energy interface states is unlikely under thermal excitation alone. Applied bias and vacancy-state accumulation must therefore overcome this intrinsic energetic preference to increase interface-state occupancy, producing the observed transition toward higher occupancy under bias voltage. The positive values of $\alpha$ and $\gamma$ are likewise physically consistent, since increasing bias voltage and increasing vacancy-state density both act to raise the interface chemical potential, thereby promoting increased interface-state occupancy and enhanced carrier injection.

The equilibrium interface-state occupancy at each bias voltage is found by solving Equation \ref{interface_equation_of_state_full}. Because direct Newton iteration in $\phi_i$ can drive the solution toward the singular limits of the logarithmic occupancy term, this equation was solved using the logit transformation $\eta=\ln[\phi_i/(1-\phi_i)]$, with $\phi_i=(1+e^{-\eta})^{-1}$. This transformation automatically enforces $0<\phi_i<1$ throughout the iteration and provides robust convergence over the bias sweep.

Now it is useful to recall the physical interpretation of the interface-state occupancy order parameter. As discussed previously, $\phi_i \approx 0$ corresponds to a low-occupancy interface condition associated with Schottky-like transport, whereas $\phi_i \approx 1$ corresponds to a highly occupied interface condition associated with more ohmic-like transport. Consequently, increasing $\phi_i$ may be interpreted as a gradual transition between these two limiting transport regimes driven by bias-induced changes in interface-state occupancy.

Based on this interpretation, several features of the solution are expected under a bias sweep. Because $\phi_i$ represents a normalized occupancy, the solution should remain bounded between zero and unity. However, neither limiting value is expected to occur. At zero bias, finite thermal energy should produce a nonzero equilibrium occupancy even in the presence of the negative chemical-potential offset $\mu_0$. Likewise, at large bias voltage the interface is not expected to become completely occupied because the stationary solution is determined by a competition between thermal mixing, interface ordering, and electrostatic effects. Furthermore, the positive values of $\alpha$ and $\gamma$ imply that increasing bias voltage and increasing vacancy-state density both act to raise the interface chemical potential, suggesting that $\phi_i$ should increase monotonically with bias voltage. Finally, the competition between the ordering and thermal occupancy terms suggests a smooth transition between low- and high-occupancy states rather than an abrupt discontinuity.

\begin{figure}
\centering
\includegraphics[scale=0.6, angle=0]{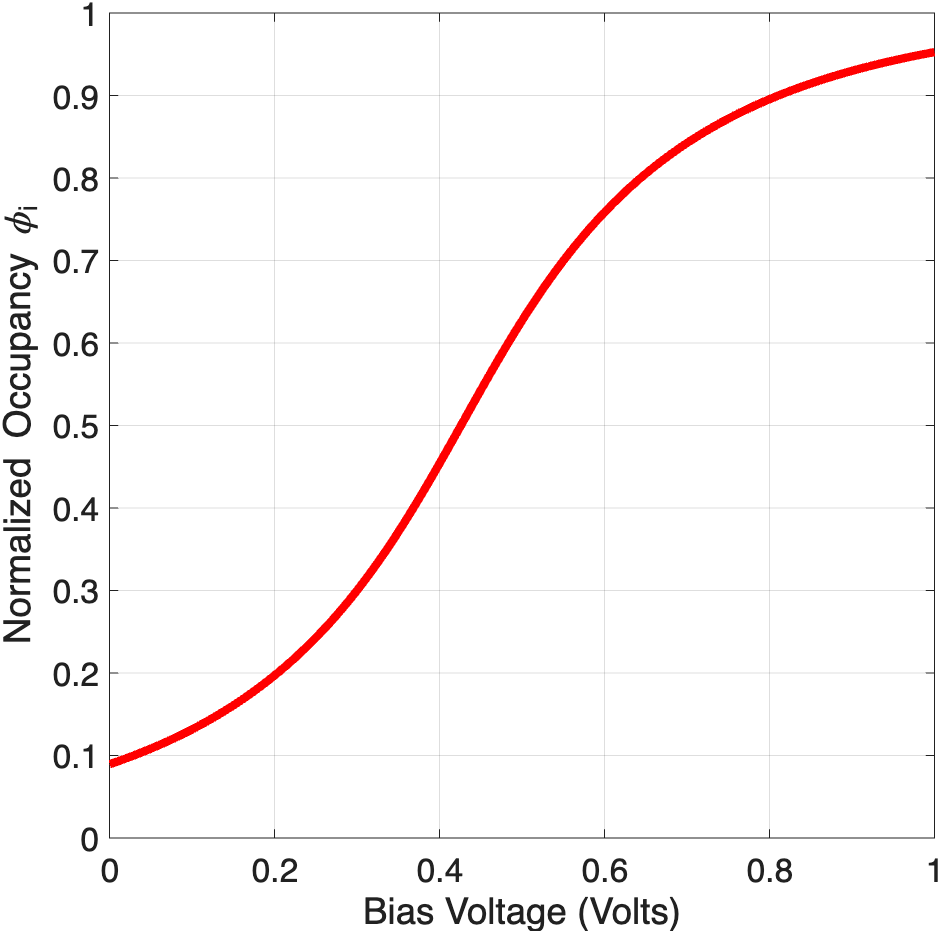}
\caption{Plot of equilibrium interface-state occupancy, $\phi_i$, versus bias voltage. The smooth monotonic increase in occupancy with bias voltage is consistent with enhanced electrostatic screening at the metal-oxide interface and the corresponding transition from Schottky-like toward increasingly ohmic-like interface behavior.}
\label{phi_sweep}
\end{figure}

Figure \ref{phi_sweep} shows the equilibrium interface-state occupancy as a function of bias voltage. Consistent with the preceding discussion, the solution remains bounded between zero and unity while increasing smoothly and monotonically with bias voltage. Physically, this behavior corresponds to a gradual transition from a low-occupancy Schottky-like interface condition toward a more highly occupied interface condition exhibiting increasingly ohmic-like behavior. The significance of this transition is that increasing interface-state occupancy enhances electrostatic screening near the metal-oxide interface. As additional interface states become occupied, charge redistribution within the interfacial region modifies the local electrostatic potential. The resulting redistribution of electrostatic potential produces effective energy-barrier lowering, thereby promoting carrier injection across the interface. Here interface-state occupancy acts as the intermediary quantity linking vacancy-state redistribution and electrostatic screening to bias-dependent lowering of the interface energy barrier and the resulting enhancement of carrier injection across the metal-oxide interface.

The interpretation of interface-state occupancy as a proxy for electrostatic screening is also consistent with prior first-principles computational studies of valence-change memory devices, which attribute resistive switching and injection modulation to oxygen-vacancy-induced screening of the Schottky interface and the resulting modification of the tunneling distance and effective transport barrier \cite{Funck2021}.

Carrier injection across the metal-oxide interface of Figure \ref{interface} is generally expected to depend exponentially on the effective interface energy-barrier. In a simplified form, this behavior may be expressed as $I \propto \exp\!\left[-\frac{E_b-\Delta E_b}{kT}\right]$, where $E_b$ is the nominal energy barrier at the metal-oxide interface and $\Delta E_b$ is the reduction in energy barrier produced by electrostatic screening and associated interfacial effects. Consequently, even modest changes in the energy barrier can produce substantial changes in carrier injection.

In the present model, the interface-state occupancy $\phi_i$ should not be interpreted as the energy-barrier height itself, but rather as a normalized proxy for the electrostatic screening processes responsible for energy-barrier lowering. As established above, increasing interface-state occupancy enhances electrostatic screening at the metal-oxide interface. The resulting redistribution of electrostatic potential lowers the energy barrier and promotes carrier injection across the interface. Because the injection process depends exponentially on energy-barrier height, it is reasonable to represent the effect of occupancy-driven energy-barrier lowering through the phenomenological relation

\begin{equation}
\label{charge_injection}
S(\phi_i)=S_0 e^{\beta \phi_i},
\end{equation}

where $S_0$ is a normalization constant and $\beta$ is a dimensionless sensitivity parameter that controls the strength of the occupancy-induced carrier-injection enhancement. Here $S(\phi_i)$ should be interpreted as a phenomenological representation of the enhanced carrier injection expected from occupancy-induced energy-barrier lowering.

\begin{figure}
\centering
\includegraphics[scale=0.6, angle=0]{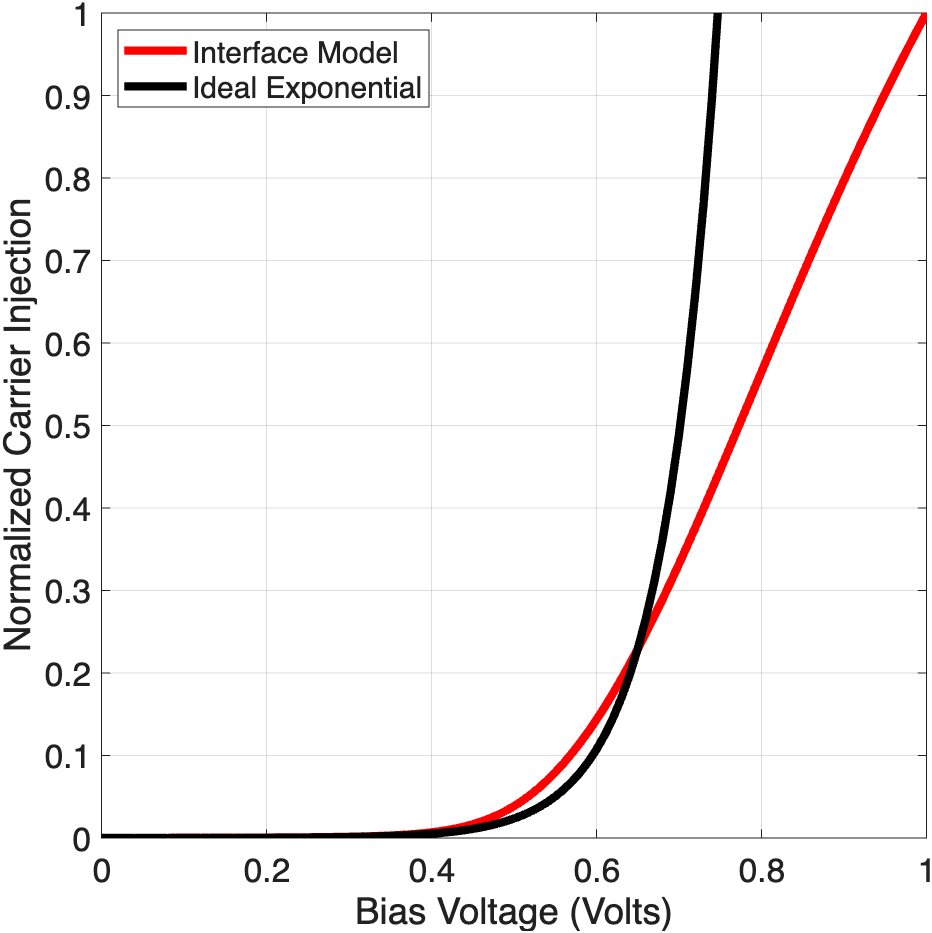}
\caption{Plot of normalized carrier injection versus bias voltage as predicted by Equation \ref{charge_injection}. For comparison, an ideal exponential response is also shown. The departure from the ideal exponential response at large bias voltage is consistent with the transition toward increasingly ohmic-like interface behavior discussed in the text.}
\label{iv_sweep}
\end{figure}

Figure \ref{iv_sweep} illustrates the resulting carrier-injection behavior predicted by Equation \ref{charge_injection}. For small interface-state occupancy, electrostatic screening is weak and the energy barrier remains large, producing relatively limited carrier injection. As occupancy increases, enhanced screening lowers the energy barrier and produces the expected exponential increase in carrier injection. Consequently, relatively modest changes in interface-state occupancy can produce substantial changes in carrier injection, consistent with the strong sensitivity expected for transport processes governed by energy-barrier modulation.

For comparison, Figure \ref{iv_sweep} also includes an ideal exponential response. While both curves exhibit similar behavior at low occupancy, the occupancy-dependent injection model progressively departs from the ideal exponential form as $\phi_i$ increases, reflecting the transition toward increasingly ohmic-like interface behavior discussed previously.



\section{Conclusion}

In this work, we extended our previously reported multiphysics phase field method for memristive thin films by introducing a variational interface-state occupancy model for metal-oxide interfaces. The proposed mean-field order parameter provides a phenomenological representation of interface-state occupancy and its influence on electrostatic screening, energy-barrier modulation, and carrier injection.

The resulting equilibrium interface-state occupancy was obtained from a stationary variational formulation and shown to exhibit physically reasonable behavior under a bias sweep, including bounded occupancy, monotonic dependence on bias voltage, and a smooth transition between low- and high-occupancy interface conditions. The model further demonstrated how increased interface-state occupancy enhances electrostatic screening and lowers the energy barrier, thereby producing the expected increase in carrier injection.

The present formulation preserves the connection to the stochastic LDOS framework developed in our earlier work while extending the model to include interface energy-barrier modulation, electrostatic screening, and carrier injection. Unlike atomistic LDOS-based approaches, the present formulation captures the essential influence of interface energy-barrier modulation through a computationally efficient continuum description that is readily integrated into multiphysics phase field simulations. In this way, the method preserves the continuum scalability and variational character of our previous work while extending its capability to represent interface-controlled transport phenomena. The resulting framework provides a practical path toward self-consistent simulation of both bulk vacancy transport and metal-oxide interface effects within a unified computational model.

\bibliographystyle{unsrt}
\bibliography{apssamp}

@PREAMBLE{
 "\providecommand{\noopsort}[1]{}" 
 # "\providecommand{\singleletter}[1]{#1}%" 
}

@article{Bragg1934,
  author = {Bragg, William Lawrence and Williams, Evan James},
  title = {The effect of thermal agitation on atomic arrangement in alloys},
  journal = {Proceedings of the Royal Society of London. Series A},
  volume = {145},
  number = {855},
  pages = {699--730},
  year = {1934},
  publisher = {The Royal Society},
}

@article{Sevic2023,
	author = {Sevic, John F.  and Kobayashi, Nobuhiko P. },
	title = {Resistive switching conducting filament electroformation with an electrothermal phase
	field method },
	journal = {Applied Physics Letters},
	volume = {123},
	year = {2023},
	}

@article{Sevic2025,
	author = {Sevic, John F. and Ambroise Juston and Kobayashi, Nobuhiko P. },
	title = {A morphologically self-consistent phase field model for the computational study of
	memristive thin film current–voltage hysteresis},
	journal = {Applied Physics Letters},
	volume = {127},
	year = {2025},
	}

@article{Juston2025,
	author = {Juston, Ambroise L. M. and Sevic, John F. and Kobayashi, Nobuhiko P. },
	title = {Interface effects of ideal electrodes on conducting filaments formation in memristive
    thin films using phase field},
	journal = {SPIE, San Diego},
	year = {2025},
	}

@book{Landau1980,
	author = {Landau, L. D. and Lifshitz, E. M.},
	title = {Statistical Physics},
	year = {1980},
	edition = {3rd},
	publisher = {Pergamon Press},
	address = {Elmsford, New York},
	}

@article{Chen2002,
	author = {Chen, Long-Qing},
	title = {Phase-Field Models for Microstructure
	Evolution},
	journal = {Annual Review of Materials Research},
	volume = {32},
	number = {1},
	pages = {113-140},
	year = {2002},
	doi = {10.1146/annurev.matsci.32.112001.132041},    
	}

@article{Funck2021,
author = {Funck, Carsten and Menzel, Stephan},
	title = {Comprehensive Model of Electron Conduction in Oxide-Based Memristive Devices},
	journal = {ACS Applied Electronic Materials},
	volume = {3},
	number = {9},
	pages = {3674-3692},
	year = {2021},
	}

\newpage
\begin{table}[t]
\centering
\caption{
Model parameters used in the interface-state occupancy simulations.
$A_i$ denotes the interface ordering coefficient,
$kTN_i$ the configurational entropy coefficient,
$\alpha$ the bias-voltage coupling coefficient,
$\gamma$ the vacancy-density coupling coefficient,
$\mu_0$ the baseline chemical-potential offset,
$S_0$ the carrier-injection normalization constant, and
$\beta$ the carrier-injection sensitivity parameter.
}
\label{table_interface_parameters}
\begin{tabular}{|c|c|c|}
\hline
Parameter & Value & Units \\
\hline
$A_i$ & 1.0 & eV \\
\hline
$kTN_i$ & 1.0 & eV \\
\hline
$g_0\epsilon_i$ & 0.10 & eV/V$^2$ \\
\hline
$\mu_0$ & -1.50 & eV \\
\hline
$\alpha$ & 1.50 & eV/V \\
\hline
$\gamma$ & 0.40 & eV \\
\hline
$n_0$ & 1.0 & normalized vacancy density \\
\hline
$S_0$ & 1.0 & dimensionless \\
\hline
$\beta$ & 10 & dimensionless \\
\hline
\end{tabular}
\end{table}

\end{document}